\documentclass[aps,prd,onecolumn,superscriptaddress,nofootinbib,10pt]{revtex4-2}

\usepackage{amsmath,amssymb,amsfonts}
\usepackage{graphicx}
\usepackage{slashed}
\usepackage{booktabs}
\usepackage{xcolor}
\usepackage{hyperref}
\usepackage{microtype}

\hypersetup{colorlinks=true,linkcolor=blue,citecolor=blue,urlcolor=blue,
  pdftitle={Tree-Level Effects of the Lorentz-Violating Coefficient c^{mu nu} in e+e- -> mu+mu- and Bhabha Scattering},
  pdfauthor={A. Ghaffary}}

\newcommand{\trace}{\mathrm{Tr}}
\newcommand{\cc}{\mathring{c}}

\begin{document}

\title{Tree-Level Effects of the Lorentz-Violating Coefficient \texorpdfstring{$c^{\mu\nu}$}{c}\\
in \texorpdfstring{$e^+e^-\to\mu^+\mu^-$}{e+e- to mu+mu-} and Bhabha Scattering}
\author{A.\! Ghaffary\footnote{abozar.gh@gmail.com}}
\affiliation{Department of Physics, Yazd University}
\date{\today}

\begin{abstract}
We compute the first-order effect of the CPT-even coefficient \(c^{\mu\nu}\) of the
minimal Standard-Model Extension on tree-level photon-exchange
\(e^+e^-\to\mu^+\mu^-\) and Bhabha scattering, including the modified fermion
propagation, state normalization, flux and phase space. For muon-pair production
(beam along \(z\), massless limit) the fractional correction is
\(-c_e^{00}-c_e^{xx}-c_e^{yy}+c_e^{zz}+c_\mu^{00}+c_\mu^{zz}\), which becomes
\(\tfrac43(\cc_\mu-\cc_e)\) for isotropic \(c^{\mu\nu}\); the components
\(c^{0j}\) drop out. For Bhabha scattering with \(|\cos\theta|<x_{\rm cut}\) the
isotropic correction is \(\kappa_{\rm B}\cc_e\), with
\(\kappa_{\rm B}\in[-3.64,-3.02]\) for \(x_{\rm cut}\in[0.5,0.9]\) and
\(\kappa_{\rm B}\to-8/3\) in the forward-dominated limit \(x_{\rm cut}\to1\).
The flavour-universal part is verified in coordinates in which the fermions are
Lorentz invariant, and the main parameters are checked numerically with explicit
Dirac matrices. No new bound is claimed.
\end{abstract}

\maketitle

\section{Introduction}
\label{sec:intro}

The Standard-Model Extension (SME)
\cite{Colladay:1997,Colladay:1998fq,Safronova:2018,Kostelecky:2011,Haghighat:2013xja}
is a model-independent framework for Lorentz violation (LV). We study the
dimension-4, CPT-even coefficient \(c^{\mu\nu}\) of charged leptons. Because it
multiplies a derivative term, it changes not only the photon vertex but also the
dispersion relation, spinors, state normalization, flux and phase space.

The general procedure for cross sections and decay rates in the SME, including
the modified normalization and flux factors, was established by Colladay and
Kosteleck\'y \cite{Colladay:2001}, who applied it to
\(e^+e^-\to2\gamma\). The importance of a consistent treatment for the anomalous
magnetic moment (AMM) was shown in Ref.~\cite{Crivellin:2022idw}. The
equivalence of a flavour-universal \(c^{\mu\nu}\) with a photon-sector
coefficient \(\tilde k=-2c\), and hence the dependence of the total muon-pair
rate on flavour differences, are also known
\cite{Colladay:1998fq,Kostelecky:2001}. We therefore do not claim a new
formalism. The question addressed here is: \emph{when the framework of
Ref.~\cite{Colladay:2001} is applied to \(e^+e^-\to\mu^+\mu^-\) and Bhabha
scattering, what are the first-order corrections, and which components of
\(c_e^{\mu\nu}\) and \(c_\mu^{\mu\nu}\) are observable?} To answer it we provide
explicit differential and total parameters, independent checks, and a
cut-specified ratio of the two channels.

A vertex-only calculation is inconsistent: \(c^{\mu\nu}=k\,\eta^{\mu\nu}\) is a
rescaling of the fermion field with no effect on massless scattering, yet a
vertex-only treatment gives a nonzero result.

Related studies of \(e^+e^-\to\mu^+\mu^-\) consider a non-minimal CPT-even
coupling at finite temperature \cite{Souza:2019} and a strong external magnetic
field combined with the muon AMM \cite{HaghighiSis:2023}. We use the metric
\((+,-,-,-)\) and natural units.

\section{Formalism}
\label{sec:SME}

For a fermion of charge \(q\) with symmetric \(c^{\mu\nu}\) and a Lorentz-invariant
photon sector (\(k_F=0\)) \cite{Colladay:1997,Colladay:1998fq},
\begin{equation}
\mathcal{L}= \tfrac12\bar\psi\big[i(\gamma^\mu+c^{\nu\mu}\gamma_\nu)D_\mu-m\big]\psi
+\mathrm{h.c.}-\tfrac14F_{\mu\nu}F^{\mu\nu},\qquad D_\mu=\partial_\mu+iqA_\mu .
\label{eq:LV_Lagrangian}
\end{equation}
Each lepton has its own \(c_l^{\mu\nu}\). The isotropic case is
\begin{equation}
c^{\mu\nu}=\cc\,\mathrm{diag}\!\left(1,\tfrac13,\tfrac13,\tfrac13\right),\qquad \cc\equiv c^{00}.
\label{eq:isotropic_direct}
\end{equation}
With
\begin{equation}
S^{\mu\nu}\equiv\eta^{\mu\nu}+c^{\mu\nu},\qquad \bar p^\mu\equiv S^{\mu\nu}p_\nu,
\qquad \Gamma^\mu=\gamma_\nu S^{\nu\mu},
\label{eq:redefined_momentum}
\end{equation}
the Dirac equation is \((\slashed{\bar p}-m)u(\bar p)=0\) and, to first order,
\begin{equation}
E(\mathbf k)=\sqrt{\mathbf k^2+m^2}-\frac{p_\mu c^{\mu\nu}p_\nu}{E}\bigg|_{E=\sqrt{\mathbf k^2+m^2}} .
\label{eq:dispersion}
\end{equation}
The canonical momentum \(p_\mu\) is conserved; \(\bar p\) is not the physical
momentum. Particles and antiparticles obey the same relation. We treat
\(c^{\mu\nu}\) perturbatively, assuming that the kinetic operator remains
invertible and the positive-energy branch is continuous in the energy range
considered. This is not a proof of stability or microcausality for arbitrary
momenta, coefficients or frames \cite{Kostelecky:2001}.

The vectors
\begin{equation}
J^a\equiv S^{a\mu}\bar p_\mu,\qquad E_N\equiv J^0,\qquad v^i=J^i/J^0
\label{eq:current}
\end{equation}
give the state normalization \(2E_N\) and the group velocity
(Appendix~\ref{app:norm}). For collinear beams along \(z\),
\begin{equation}
d\sigma=\frac{|\mathcal M|^2}{4\,|J_1^0J_2^z-J_1^zJ_2^0|}\,d\Phi_2,\qquad
d\Phi_2=(2\pi)^4\delta^4(\cdots)\prod_f\frac{d^3p_f}{(2\pi)^3\,2E_{N,f}} .
\label{eq:flux}
\end{equation}
We hold \(s=q^2\), \(q=p_1+p_2\), fixed in the frame \(\mathbf q=0\).

A flavour-universal \(c^{\mu\nu}\) can be removed from the fermions by
\(x=Ay\), \(A^\mu{}_\rho=\delta^\mu_\rho+c^{\mu\sigma}\eta_{\sigma\rho}\), at
the price of a photon sector with \(\tilde k=-2c\) \cite{Crivellin:2022idw}. For
a magnetic field along \(z\) the tree-level AMM shift is
\(a_l=-(c_l^{11}+c_l^{22})\) \cite{Crivellin:2022idw}, so that in the isotropic
case
\begin{equation}
\delta a_l=-\tfrac23\,\cc_l .
\label{eq:amm_relation}
\end{equation}
Ref.~\cite{Aghababaei:2017bei} reports no isotropic effect on the muon AMM. We
follow Ref.~\cite{Crivellin:2022idw}, which includes the modified propagation.
The AMM enters here only as a re-expression of results.

\section{\texorpdfstring{\(e^+e^-\to\mu^+\mu^-\)}{e+e- to mu+mu-}}
\label{sec:muon}

\IfFileExists{11.jpg}{%
\begin{figure}[t]
\centering\includegraphics[width=0.28\textwidth]{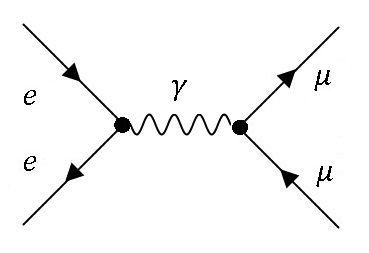}
\caption{\(s\)-channel photon exchange for \(e^+e^-\to\mu^+\mu^-\).}
\end{figure}}{}

With \(e^-\) along \(+z\), \(j^{(e)}_\nu=\bar v(\bar p_2)\gamma_\nu u(\bar p_1)\) and
\(j^{(\mu)}_\sigma=\bar u(\bar p_3)\gamma_\sigma v(\bar p_4)\),
\begin{equation}
\mathcal M=\frac{ie^2}{s}\,S_{(e)}^{\nu\alpha}\,\eta_{\alpha\beta}\,S_{(\mu)}^{\sigma\beta}\,
j^{(e)}_\nu j^{(\mu)}_\sigma .
\label{eq:amp_direct_muon}
\end{equation}
In the massless limit
\begin{equation}
\frac{d\sigma}{d\Omega}=\frac{d\sigma_{\rm SM}}{d\Omega}
\Big[1+\sum_{\alpha\le\beta}\big(r^{(e)}_{\alpha\beta}c_e^{\alpha\beta}
+r^{(\mu)}_{\alpha\beta}c_\mu^{\alpha\beta}\big)\Big],\qquad
\frac{d\sigma_{\rm SM}}{d\Omega}=\frac{\alpha^2(1+\cos^2\theta)}{4s},
\label{eq:diff_master}
\end{equation}
with \(r_{\alpha\beta}(\theta,\phi)\) given in Table~\ref{tab:differential}. The
angles refer to the \emph{canonical} momentum of \(\mu^-\); the measured
velocity direction differs at first order.

\begin{table}[t]
\caption{Differential parameters for \(e^+e^-\to\mu^+\mu^-\) (massless), with
\(D_\theta=1+\cos^2\theta\) and \(s_\theta=\sin\theta\). \(\Delta\) is the
squared-amplitude part and \(r\) the full parameter.}
\label{tab:differential}
\renewcommand{\arraystretch}{1.35}
\begin{tabular}{lcccc}
\toprule
\(\alpha\beta\) & \(\Delta^{(e)}\) & \(r^{(e)}\) & \(\Delta^{(\mu)}\) & \(r^{(\mu)}\)\\
\midrule
\(tt\) & \(2\) & \(-1\) & \(2\) & \(+1\)\\
\(xx\) & \(-\dfrac{2(1-s_\theta^2\cos^2\phi)}{D_\theta}\) & same &
\(2s_\theta^2\cos^2\phi-\dfrac2{D_\theta}\) & \(5s_\theta^2\cos^2\phi-\dfrac2{D_\theta}\)\\
\(yy\) & \(-\dfrac{2(1-s_\theta^2\sin^2\phi)}{D_\theta}\) & same &
\(2s_\theta^2\sin^2\phi-\dfrac2{D_\theta}\) & \(5s_\theta^2\sin^2\phi-\dfrac2{D_\theta}\)\\
\(zz\) & \(0\) & \(+1\) & \(-\dfrac{2\cos^2\theta\,s_\theta^2}{D_\theta}\) &
\(\dfrac{\cos^2\theta(5\cos^2\theta+1)}{D_\theta}\)\\
\(xy\) & \(\dfrac{4s_\theta^2\sin\phi\cos\phi}{D_\theta}\) & same &
\(4s_\theta^2\sin\phi\cos\phi\) & \(10s_\theta^2\sin\phi\cos\phi\)\\
\(xz\) & \(0\) & \(0\) & \(\dfrac{4s_\theta\cos^3\theta\cos\phi}{D_\theta}\) &
\(\dfrac{2(8-5s_\theta^2)s_\theta\cos\theta\cos\phi}{D_\theta}\)\\
\(yz\) & \(0\) & \(0\) & \(\dfrac{4s_\theta\cos^3\theta\sin\phi}{D_\theta}\) &
\(\dfrac{2(8-5s_\theta^2)s_\theta\cos\theta\sin\phi}{D_\theta}\)\\
\(0x,0y,0z\) & \(0\) & \(0\) & \(0\) & \(0\)\\
\bottomrule
\end{tabular}
\end{table}

Integration over the full solid angle gives
\begin{equation}
\frac{\sigma_{\rm LV}}{\sigma_{\rm SM}}\bigg|_{\mu\mu}
=1-c_e^{00}-c_e^{xx}-c_e^{yy}+c_e^{zz}+c_\mu^{00}+c_\mu^{zz}+\mathcal O(c^2),
\label{eq:muon_coefficients}
\end{equation}
and for isotropic coefficients
\begin{equation}
\frac{\sigma_{\rm LV}}{\sigma_{\rm SM}}\bigg|_{\mu\mu}^{\rm iso}
=1+\tfrac43\left(\cc_\mu-\cc_e\right)
=1-2\left(\delta a_\mu-\delta a_e\right).
\label{eq:muon_isotropic}
\end{equation}
A vertex-only calculation would instead give \(\tfrac23(\cc_e+\cc_\mu)\). The
asymmetry between the two flavours arises because the initial-state electrons
enter through the flux and normalization, whereas the final-state muons enter
through the phase space. For \(c^{00}\) both vertices contribute \(+2c^{00}\) to
the squared amplitude, and the opposite signs of the full parameters come
entirely from these kinematic factors (Appendix~\ref{app:kin}).

In the \emph{total} cross section there is no \(\mathcal O(m_\mu^2/E_0^2)\)
correction to the LV parameters; the first muon-mass shift is
\(\mathcal O(m_\mu^4)\). The \emph{differential} parameters do receive
\(\mathcal O(m_\mu^2)\) corrections, which are not given here. Electron-mass
corrections are listed in Appendix~\ref{app:mass}. The \(c^{0j}\) cancel in the
massless differential cross section because the energy shifts of particle and
antiparticle are opposite.

\section{Bhabha scattering}
\label{sec:bhabha}

\IfFileExists{22.jpg}{%
\begin{figure}[t]
\centering\includegraphics[width=0.45\textwidth]{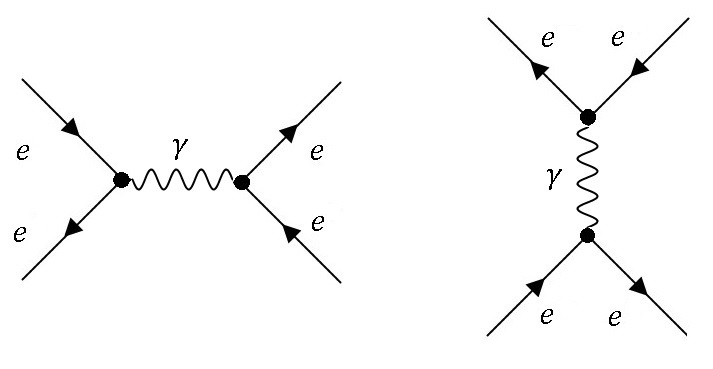}
\caption{Photon-exchange contributions to Bhabha scattering.}
\end{figure}}{}

For \(e^-(p_1)e^+(p_2)\to e^-(p_3)e^+(p_4)\) we include the \(s\)-channel,
\(t\)-channel (\(t=(p_1-p_3)^2\), canonical momenta) and interference terms; all
legs carry the same \(c^{\mu\nu}\). The SM result is recovered for \(c=0\),
\(c^{\mu\nu}=k\eta^{\mu\nu}\) gives no effect for \(m=0\), and \(c^{0j}\) does
not contribute. The total rate diverges in the forward direction, so we impose
\(|x|<x_{\rm cut}\), \(x\equiv\cos\theta\). Averaging the parameters of
Appendix~\ref{app:bhabha} with the SM weight gives
\begin{equation}
\frac{\sigma_{\rm LV}}{\sigma_{\rm SM}}\bigg|_{\rm Bh}^{\rm iso}
=1+\kappa_{\rm B}\cc_e=1-\tfrac32\kappa_{\rm B}\,\delta a_e,\qquad
\kappa_{\rm B}=\langle r_{tt}\rangle+\tfrac13\big(2\langle r_{xx}\rangle+\langle r_{zz}\rangle\big),
\label{eq:bhabha_iso}
\end{equation}
with the values in Table~\ref{tab:bhabha_kappa}. As \(x_{\rm cut}\to1\) the
average is dominated by the forward region, where \(r_{tt}\to-2\),
\(r_{zz}\to-2\) and \(\langle r_{xx}\rangle_\phi\to0\), so that
\(\kappa_{\rm B}\to-8/3\). For isotropic \(c^{\mu\nu}\) the velocity and
canonical directions coincide at this order, so the cut is unambiguous. For
anisotropic coefficients the cut should be defined on the velocity direction;
we do not treat that case.

\begin{table}[t]
\caption{Cut-averaged Bhabha parameters and the coefficient of \(\cc_e\) in
\(\mathcal R_{\rm th}-1\), Eq.~\eqref{eq:double_iso}.}
\label{tab:bhabha_kappa}
\begin{tabular}{lccccc}
\toprule
\(x_{\rm cut}\) & \(\langle r_{tt}\rangle\) & \(\langle r_{xx}\rangle=\langle r_{yy}\rangle\) &
\(\langle r_{zz}\rangle\) & \(\kappa_{\rm B}\) & \(-(4/3+\kappa_{\rm B})\)\\
\midrule
0.5 & \(-2.73\) & \(-0.18\) & \(-2.37\) & \(-3.64\) & \(+2.31\)\\
0.7 & \(-2.56\) & \(-0.008\) & \(-2.54\) & \(-3.41\) & \(+2.08\)\\
0.9 & \(-2.26\) & \(+0.11\) & \(-2.49\) & \(-3.02\) & \(+1.68\)\\
0.99 & \(-2.04\) & \(+0.04\) & \(-2.13\) & \(-2.73\) & \(+1.39\)\\
\(\to1\) & \(-2\) & \(0\) & \(-2\) & \(-8/3\) & \(+4/3\)\\
\bottomrule
\end{tabular}
\end{table}

\section{Cut-specified comparison ratio}
\label{sec:double}

For the inclusive muon-pair rate and the Bhabha rate with
\(|\cos\theta|<x_{\rm cut}\) we define
\begin{equation}
\mathcal{R}_{\rm th}(x_{\rm cut})\equiv
\frac{\sigma_{\mu\mu}^{\rm incl}/\sigma_{\mu\mu,\rm SM}^{\rm incl}}
{\sigma_{\rm Bh}(x_{\rm cut})/\sigma_{\rm Bh,SM}(x_{\rm cut})},
\label{eq:doubleratio}
\end{equation}
which for isotropic coefficients is
\begin{equation}
\mathcal{R}_{\rm th}-1=\tfrac43\,\cc_\mu-\left(\tfrac43+\kappa_{\rm B}(x_{\rm cut})\right)\cc_e+\mathcal O(c^2).
\label{eq:double_iso}
\end{equation}
In the forward-dominated limit this becomes \(\tfrac43(\cc_\mu+\cc_e)\). The
ratio compares two integrated rates; it does not probe angular shapes and is not
a directly measured luminosity-normalized quantity. A luminosity monitor is
typically a small-angle annulus, and an experimental application requires its
actual acceptance, the muon-pair acceptance, radiative corrections, detector
response and backgrounds.

\section{Independent checks}
\label{sec:crosscheck}

\paragraph{Transformed coordinates.}
For flavour-universal \(c^{\mu\nu}\), the coordinates \(y\) of
Sec.~\ref{sec:SME} give ordinary Dirac fermions with momenta \(\bar p\) and a
Maxwell field on the constant metric
\(G^{\rho\kappa}=(A^{-1}\eta A^{-T})^{\rho\kappa}\), with propagator
\begin{equation}
D_{\rho\sigma}(q)=\frac{-i\,g_{\rho\sigma}}{|\det A|\;\hat q_\kappa G^{\kappa\lambda}\hat q_\lambda},\qquad
g=A^{T}\eta A,\qquad \hat q=A^{T}q .
\label{eq:photon_y}
\end{equation}
For \(c^{\mu\nu}\) with entries only in the \((t,z)\) block and on the \((x,y)\)
diagonal, \(d\sigma_x=A^x{}_xA^y{}_y\,d\sigma_y\). We compared differential cross
sections at fixed canonical direction for
\(c^{00}=0.7,\ c^{0z}=0.45,\ c^{zz}=-0.4,\ c^{xx}=0.5,\ c^{yy}=-0.2\) (times a
small parameter). The two methods agree to \(10^{-6}\) or better
(Table~\ref{tab:crosscheck}). This tests only the sum of the two vertex
contributions; their separation rests on the normalization analysis of
Appendix~\ref{app:derivation} and on the direct numerical calculation below.

\begin{table}[t]
\caption{First-order universal parameter; transformed-coordinate and direct
calculations agree to the digits shown, up to \(10^{-6}\).}
\label{tab:crosscheck}
\begin{tabular}{ccc}
\toprule
\((\theta,\phi)\) & \(\mu\mu\) & Bhabha\\
\midrule
(0.90, 0.40) & \(-0.035470\) & \(-0.424732\)\\
(1.30, 2.10) & \(-1.693782\) & \(-0.945787\)\\
(2.00, 5.00) & \(-2.329520\) & \(-2.159097\)\\
(2.60, 1.00) & \(-1.875930\) & \(-2.547955\)\\
\bottomrule
\end{tabular}
\end{table}

\paragraph{Direct numerical calculation.}
A Wolfram Language code (supplementary file \texttt{sme\_check.m}) uses explicit
Dirac matrices, solves the on-shell conditions numerically and extracts
first-order parameters by finite differences, without using the closed-form
expressions as input. It reproduces the SM limits,
\(\langle|\mathcal M_{\mu\mu}|^2\rangle=e^4(1+\cos^2\theta)\) and
\(\langle|\mathcal M_{\rm Bh}|^2\rangle=2e^4[(s^2+u^2)/t^2+(t^2+u^2)/s^2+2u^2/(st)]\).
Its coverage and accuracy are:
(i) muon-pair differential parameters, all ten components including \(xz,yz\),
both vertices, four angles: better than \(10^{-7}\);
(ii) muon-pair totals and electron-mass corrections: \(10^{-6}\);
(iii) Bhabha \(r_{tt},r_{xx},r_{yy},r_{zz}\) and the vanishing of the \(c^{0j}\)
parameters, and \(\kappa_{\rm B}\) for \(x_{\rm cut}=0.5,0.7,0.9\): \(10^{-5}\)
or within the quoted rounding. The off-diagonal Bhabha components,
\(Z\) exchange and anisotropic velocity-direction cuts are not covered.

\section{Discussion}
\label{sec:discussion}

\paragraph{Observable components.}
At first order the total muon-pair rate depends on \(c^{00}\), the spatial trace
and the component \(c^{nn}=n^in^jc^{ij}\) along the beam direction \(\hat n\).
It does not depend on \(c^{0j}\), and a flavour-universal isotropic coefficient
cancels in this channel (but not in Bhabha scattering with a central cut).

\paragraph{Sidereal dependence.}
In the Sun-centred frame, the time dependence in the laboratory enters through
\(c^{nn}(t)=n^I(t)\,n^J(t)\,c^{IJ}\). Rotation about the Earth's axis \(Z\) with
frequency \(\omega_\oplus\) keeps \(n_Z\) constant. The coefficients
\(c^{XZ},c^{YZ}\) produce modulations at \(\omega_\oplus\), while \(c^{XY}\) and
\(c^{XX}-c^{YY}\) produce modulations at \(2\omega_\oplus\). The terms in
\(c^{ZZ}\) and \(c^{XX}+c^{YY}\) are constant, and \(c^{0j}\) does not enter. For
a horizontal beam at azimuth \(\phi_b\) (measured from south) at colatitude
\(\chi\), \(n_Z=-\sin\chi\cos\phi_b\); the parameter of \(c^{ZZ}\) is then
\(2n_Z^2-1\) for the electron and \(n_Z^2\) for the muon. A quantitative
sidereal analysis requires the actual beam orientation and is not performed.

\paragraph{Existing bounds.}
Vacuum Cherenkov radiation and photon decay
\cite{Kostelecky:2006,Schreck:2017,Crivellin:2022idw} constrain \(c^{\mu\nu}\)
far more strongly than any cross-section measurement. Hohensee \textit{et al.}
\cite{Hohensee:2009} obtained
\(-5.8\times10^{-12}\le\tilde\kappa_{\rm tr}-\tfrac43c_e^{00}\le1.2\times10^{-11}\).
Under the assumption \(k_F=0\) made here this directly constrains the electron
coefficient,
\begin{equation}
-9.0\times10^{-12}\le c_e^{00}\le 4.4\times10^{-12}.
\end{equation}
LEP synchrotron losses give a still stronger limit on isotropic LV, at the
\(5\times10^{-15}\) level \cite{Altschul:2009}. With cross-section precision of
order \(10^{-3}\) \cite{LEP:2000b}, the scattering channels studied here are not
competitive for \(c_e\). Ref.~\cite{HaghighiSis:2023} quotes
\(c_{TT}+0.029\,c_{XX}+0.07\,c_{YY}+0.039\,c_{ZZ}<5.76\times10^{-7}\) for the
muon sector in a strong magnetic field; the different formulation prevents a
direct comparison.

\paragraph{Limitations.}
The calculation is a tree-level photon-exchange template, first order in
\(c^{\mu\nu}\), and is not directly applicable near the \(Z\) pole. At low
energies muon-mass effects (\(4m_\mu^2/s\) is about \(4.5\%\) at
\(\sqrt s=1\) GeV and \(0.3\%\) at 3.8 GeV) affect the SM rate and the
differential parameters. Radiative corrections and realistic acceptances are
also required for any experimental application.

\section{Conclusions}
\label{sec:conclusions}

Applying the established SME cross-section framework to
\(e^+e^-\to\mu^+\mu^-\) and Bhabha scattering, we obtained explicit first-order
parameters. The isotropic muon-pair correction is
\(\tfrac43(\cc_\mu-\cc_e)\), the Bhabha correction is \(\kappa_{\rm B}\cc_e\),
running from \(-3.64\) at \(x_{\rm cut}=0.5\) towards \(-8/3\) for
\(x_{\rm cut}\to1\), and \(c^{0j}\) drops out. These results identify the
observable combinations and the pitfall of a vertex-only treatment; they do not
improve existing bounds.

\appendix
\section{Derivation}
\label{app:derivation}

\subsection{Normalization, velocity and flux}
\label{app:norm}
The U(1) current is \(j^\mu=\bar\psi\,\Gamma^\mu\psi\). With \(\bar uu=2m\) and
\(\bar u\gamma_\nu u=2\bar p_\nu\) one has \(j^0=2J^0\), hence \(E_N=J^0\). From
\(f(p)=\bar p^2-m^2=0\) and \(\partial f/\partial p_\alpha=2J^\alpha\) follows
\(v^i=J^i/J^0\), so that \(E_{N1}E_{N2}|v_1-v_2|=|J_1^0J_2^z-J_1^zJ_2^0|\). For a
two-body final state with \(\mathbf p_3=-\mathbf p_4=k'\hat n\),
\begin{equation}
\frac{d\sigma}{d\Omega}=\frac{\langle|\mathcal M|^2\rangle\,k'^2}
{64\pi^2F_NE_{N3}E_{N4}D_{\rm kin}},\qquad
F_N=|J_1^0J_2^z-J_1^zJ_2^0|,\quad D_{\rm kin}=\frac{d(E_3+E_4)}{dk'} .
\label{eq:dsigma_master}
\end{equation}

\subsection{First-order massless kinematics}
\label{app:kin}
The particle/antiparticle energies for momenta \(\pm k\hat n\) are
\(E_\pm=k[1-(c^{00}\mp2c^{0n}+c^{nn})]\). Fixing \(E_++E_-=\sqrt s=2E_0\),
\begin{align}
k_e&=E_0(1+c_e^{00}+c_e^{zz}), & k'_\mu&=E_0(1+c_\mu^{00}+c_\mu^{nn}),\\
F_N&=2E_0^2(1+3c_e^{00}-c_e^{zz}), & D_{\rm kin}&=2(1-c_\mu^{00}-c_\mu^{nn}),
\end{align}
and \(E_{N3}E_{N4}=E_0^2(1+4c_\mu^{00})\). The relative changes are therefore
\(-(3c_e^{00}-c_e^{zz})\) from \(1/F_N\) and \(-c_\mu^{00}+3c_\mu^{nn}\) from
\(k'^2/(E_{N3}E_{N4}D_{\rm kin})\).

\subsection{Squared amplitude}
\label{app:amp}
With
\(T^{(e)}_{\nu\nu'}=\trace[(\slashed{\bar p}_2-m_e)\gamma_\nu(\slashed{\bar p}_1+m_e)\gamma_{\nu'}]\),
\(T^{(\mu)}_{\sigma\sigma'}=\trace[(\slashed{\bar p}_3+m_\mu)\gamma_\sigma(\slashed{\bar p}_4-m_\mu)\gamma_{\sigma'}]\)
and \(L_{(l)}^{\alpha\alpha'}=S_{(l)}^{\nu\alpha}S_{(l)}^{\nu'\alpha'}T^{(l)}_{\nu\nu'}\),
\begin{equation}
\langle|\mathcal M|^2\rangle=\frac{e^4}{4s^2}\,
\eta_{\alpha\beta}\eta_{\alpha'\beta'}L_{(e)}^{\alpha\alpha'}L_{(\mu)}^{\beta\beta'} .
\end{equation}
The full parameters follow from the squared-amplitude parts \(\Delta\) as
\(r^{(e)}_{\alpha\beta}=\Delta^{(e)}_{\alpha\beta}-(3\delta_{\alpha0}\delta_{\beta0}-\delta_{\alpha z}\delta_{\beta z})\)
and, for spatial \(\alpha,\beta\),
\(r^{(\mu)}_{\alpha\beta}=\Delta^{(\mu)}_{\alpha\beta}+3\,n_\alpha n_\beta\) (doubled
for off-diagonal entries), with
\(r^{(\mu)}_{tt}=\Delta^{(\mu)}_{tt}-1\).

\subsection{Electron-mass corrections to the totals}
\label{app:mass}
With \(\mu_e^2\equiv m_e^2/E_0^2\) and
\(\sigma_{\rm SM}=\frac{4\pi\alpha^2}{3s}(1+\mu_e^2+\mathcal O(m^4))\), the
parameters are those of Table~\ref{tab:mass}. For \(\cc_e=\cc_\mu=\cc\) the
isotropic correction is \(-2\mu_e^2\cc\).

\begin{table}[h]
\caption{Total parameters to \(\mathcal O(m_e^2)\); the \(0j\) entries vanish.}
\label{tab:mass}
\begin{tabular}{lccc}
\toprule
 & \(tt\) & \(xx=yy\) & \(zz\)\\
\midrule
electron vertex & \(-1-2\mu_e^2\) & \(-1+\tfrac12\mu_e^2\) & \(1-\mu_e^2\)\\
muon vertex & \(+1\) & \(\tfrac12\mu_e^2\) & \(1-\mu_e^2\)\\
\bottomrule
\end{tabular}
\end{table}

\subsection{Bhabha scattering}
\label{app:bhabha}
With \(G^\alpha=\gamma_\nu S^{\nu\alpha}\),
\begin{equation}
\langle|\mathcal M|^2\rangle=\frac{e^4}{4}\left[
\frac{\Sigma_s}{s^2}+\frac{\Sigma_t}{t^2}-\frac{2\Sigma_{st}}{st}\right],
\end{equation}
where \(\Sigma_{s}\) and \(\Sigma_t\) are the squared \(s\)- and \(t\)-channel
traces and, for \(m=0\),
\(\Sigma_{st}=\trace[\slashed{\bar p}_2G^{\alpha}\slashed{\bar p}_1G^{\beta}
\slashed{\bar p}_3G_{\alpha}\slashed{\bar p}_4G_{\beta}]\). The differential
parameters (massless, equal \(c\) on all legs, \(x=\cos\theta\)) are
\begin{align}
r_{tt}&=-\frac{2(x^3+3x^2-x+13)}{(3+x^2)^2},\qquad
r_{zz}=\frac{5x^6-2x^5+17x^4-10x^3-3x^2-20x-19}{(3+x^2)^2},\\
r_{xx}&=\frac{\cos^2\phi\,(-5x^6+2x^5-17x^4+12x^3+17x^2-14x+5)-2x^3-10x^2+18x-6}{(3+x^2)^2},
\end{align}
and \(r_{yy}\) follows from \(\cos^2\phi\to\sin^2\phi\). Cut averages use the
weight \(W=(3+x^2)^2/(1-x)^2\) over \(|x|<x_{\rm cut}\) and all \(\phi\).

\section*{Acknowledgments}
The author is grateful to Dr. M. Schreck for his careful reading of the manuscript, his valuable comments, and his helpful suggestions that improved the clarity of this work. The author would also like to thank Dr. Z. Rezaei for her helpful discussions and support.

\end{document}